# Framing substitution and proxy confidence: a qualitative study of medical students’ LLM use during clerkships

**Authors:** Eric P. Mason[1,2], Arpit Mathur[1], Truanne Chen[1], Ethan Wu[2], Venkatesh Sivaraman[3], Katelyn Morrison[1,†], Jeremy Kahn[4], Casey N. McQuade[5], Deborah DiNardo[5], Adam Perer[1*]

[1]Human-Computer Interaction Institute, Carnegie Mellon University, Pittsburgh, PA, USA
[2]University of Pittsburgh School of Medicine, Pittsburgh, PA, USA
[3]Department of Epidemiology and Biostatistics, University of California, San Francisco, San Francisco, CA, USA
[4]Department of Critical Care Medicine, University of Pittsburgh School of Medicine, Pittsburgh, PA, USA
[5]Department of Medicine, University of Pittsburgh School of Medicine, Pittsburgh, PA, USA
†Present address: Microsoft, Redmond, WA, USA
*Corresponding author (adamperer@cmu.edu)

**Abstract:** Large language models (LLMs) are widely used in medical education, but their impact on medical students' clinical reasoning is unknown. We conducted semi-structured interviews with 20 U.S. medical students on LLM use during clinical clerkships. Using clinical sensemaking as an analytic framework, we identified three usage types by when students used LLMs during the clinical reasoning process: Scaffolders, Delayers, and Avoiders. We identified two mechanisms by which LLM use was perceived to influence reasoning development. Framing substitution, in which students adopt LLM-generated interpretations in place of their own initial problem formulation, and proxy confidence, in which students present LLM-generated reasoning confidently without a corresponding level of understanding. Evaluation pressure and clinical complexity were perceived to influence vulnerability to these mechanisms. Our findings provide empirical accounts of how never-skilling, mis-skilling, and false proficiency may emerge during training alongside LLMs, providing insight into curriculum design, LLM development, and medical schools’ LLM policies.

## Introduction

Large language models (LLMs) and Artificial Intelligence (AI)-based systems are increasingly used as part of medical training. LLMs provide rapid access to medical knowledge, support diagnostic reasoning, and are being actively used by medical students[1,2]. As these systems become embedded in medical training, they are increasingly becoming a part of how trainees learn clinical reasoning. Medical students are in a foundational education period in which they develop core competencies involved in clinical reasoning, such as: illness scripts, the ability to construct representations of clinical problems, and how to reason under uncertainty [3,4]. If medical students consult LLMs too early in education, there are major theoretical concerns that these tools may cause negative cognitive effects that hinder the development of independent clinical reasoning skills [5].

Clinical reasoning is essential for safe and effective medical practice, as it underpins a physician's ability to accurately diagnose and treat patients [6]. Thus, understanding how LLMs can assist with clinical reasoning development has become an emerging area of interest. Existing literature has studied how LLMs can function as educational tools for medical students in contexts such as standardized patients for communication training, United States Medical Licensing Exam (USMLE) board preparation, knowledge acquisition, and clinical reasoning practice and feedback [7–10]. Collectively, these studies suggest that LLMs can support the development of core competencies in clinical reasoning. However, these studies primarily assess model performance or educational utility within controlled or simulated environments, leaving a gap in understanding their actual use by students in clinical settings [2,10–15].

In the U.S. medical education system, clinical clerkships are a formative stage of training during which students develop clinical reasoning skills through supervised participation in patient care. Investigating how medical students use LLMs during clerkships is particularly important because prior work on AI-assisted decision-making in medicine has shown that users with less domain expertise may be more susceptible to automation bias and overreliance [16–18]. As medical students are still developing clinical reasoning skills, they may be especially vulnerable to these effects. Recent work has theorized potential cognitive consequences of LLM use on clerkships, including concepts such as never-skilling, mis-skilling, and false proficiency [5]. However, these concerns remain largely theoretical, as there is limited empirical evidence describing how students engage with LLMs during clerkships [14]. Despite the lack of formal guidance, medical students are already incorporating these tools into their clinical workflows, with the potential for negative consequences on the development of their clinical reasoning skills [1,2]. Therefore two important unanswered questions are (1) how do medical students use LLMs during clerkships and (2) how do students perceive these tools as influencing the development of their clinical reasoning?

To better understand how LLMs may influence clinical reasoning development, we draw on theories of clinical sensemaking, a learning framework which conceptualizes how medical students learn clinical reasoning [19]. According to Koufidis et al, clinical sensemaking has three interconnected activities (1) framing the clinical situation into a meaningful problem representation, (2) inquiry into relevant aspects of the encounter, and taking (3) action appropriate for the circumstances in the face of uncertainty (Fig. 1a). Rather than focusing primarily on diagnostic accuracy or decision outcomes, clinical sensemaking emphasizes how trainees make clinical situations intelligible and manageable (Fig. 1b). This perspective is relevant for studying LLM use in clinical reasoning, because these systems can generate clinically plausible explanations, differential diagnoses, and management recommendations that may become incorporated into multiple stages of the clinical sensemaking process [15]. Examining LLM use through a clinical sensemaking lens therefore provides an opportunity to understand how these tools become incorporated into the development of clinical reasoning itself.

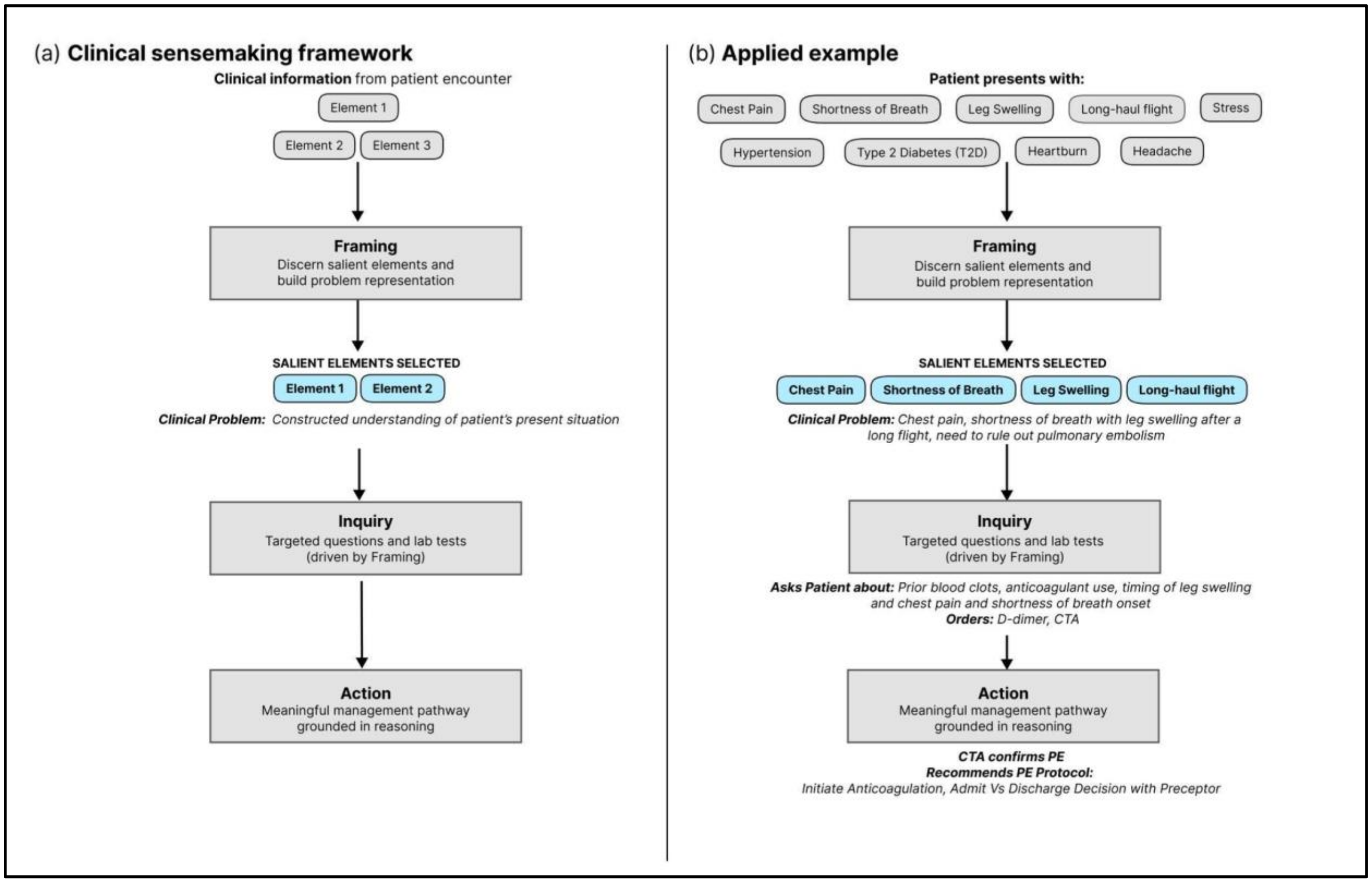

**Figure 1. Clinical sensemaking framework (adapted from Koufidis et al.) and applied example.** (a) illustrates the clinical sensemaking framework as an analytic lens for understanding student reasoning. A student takes in clinical information from the patient encounter and progresses through three interconnected phases: framing, in which salient elements are discerned and a clinical problem is constructed; inquiry, in which the clinical problem drives targeted questions and lab tests; and action, in which a meaningful management pathway is selected. The black arrow denotes the typical student workflow. (b) Shows an applied example using an illustrative clinical case. A student presented with a patient constructs a clinical problem during framing by selecting salient elements (chest pain, shortness of breath, leg swelling, and long-haul flight) and filtering contextually less relevant information. These elements combine to form a coherent problem representation and leads them to suspect a diagnosis of pulmonary embolism (PE). This clinical problem then drives inquiry, in which the student asks targeted questions and recommends a D-dimer and Computed Tomography Angiography (CTA). Finally, during action, the student diagnoses PE and selects an appropriate management pathway, initiating anticoagulation and makes an admission decision in consultation with their attending.

In this study, we aimed to characterize how medical students use LLMs during clinical reasoning and whether they perceive these tools as influencing their clinical reasoning development. We conducted semi-structured interviews with 20 U.S. medical students who had clinical clerkship experience. Participants recalled their most recent episode of clinical uncertainty and described any LLM use, including the timing of use within the clinical reasoning process and the role it played during each step. Participants also reflected broadly on factors influencing their LLM use. Using clinical sensemaking as an analytic lens we deductively and inductively examined how LLMs entered each phase of clinical sensemaking: framing, inquiry, and action. Our analysis revealed three distinct usage types (Scaffolders, Delayers, and Avoiders) based on whether and when participants incorporated LLM-generated interpretations of a clinical case into clinical sensemaking. These usage types reflected participants’ intent to regulate how LLM-generated interpretations influenced their clinical reasoning. In addition, we identified two emergent mechanisms through which participants perceived that LLM outputs were shaping the development of their clinical reasoning skills. (1) Framing substitution, in which participants adopted LLM-generated interpretations of a clinical case in place of their own initial problem representation (e.g., a student who inputs a patient’s history into an LLM and adopts its differential as their starting point for reasoning). (2) Proxy confidence, in which participants presented LLM-generated interpretations with confidence that did not correspond to their independent understanding (e.g., a student confidently presents an LLM-generated management plan to their attending but cannot explain the underlying reasoning when questioned). Susceptibility to framing substitution and proxy confidence were perceived to be shaped by contextual factors, including evaluation culture and specialty-specific demands. Our findings reveal that through distinct usage types, medical students attempt to actively self-regulate LLM influence on their clinical reasoning. As LLMs become increasingly integrated into clinical training, instruction and mentorship may be necessary to support effective LLM use while promoting independent reasoning development.

# Results

## Participant characteristics

Twenty U.S medical students were interviewed between January and March 2026; participant characteristics are described in Table 1. Interviews lasted a median of 31 min (range 25-47 min).

**Table 1.** Participant Characteristics

| **Characteristic** | ***N*** |
| --- | --- |
| Institutions | 6 |
| Year in Training | |
| MS3 | 11 |
| MS4 | 9 |
| Used AI-based tools in medical training * | |
| Yes | 17 |
| No | 2 |
| AI-based tools used | |
| OpenEvidence | 17 |
| ChatGPT | 15 |
| Perplexity | 5 |
| Microsoft Co-Pilot / Bing AI | 1 |
| * One participant declined to answer this question in our survey | |

## LLM Usage Strategies

All participants reported receiving little or no instructions regarding how LLMs should be used during clinical clerkships for clinical reasoning, leaving them to individually determine how to use these tools. Three usage types emerged from our analysis, distinguished by whether and when participants incorporated LLM-generated interpretations of a clinical case (including explanations of clinical findings, differential diagnoses, and management recommendations) into their clinical sensemaking: Scaffolders, Delayers, and Avoiders. Scaffolders incorporated LLM-generated interpretations of a clinical case (hereafter, LLM-generated interpretations) during early framing, Delayers during inquiry and action, and Avoiders did not incorporate them into any phases of clinical sensemaking. These classifications reflect predominant usage patterns and are not meant to describe behavior in every clinical case. Participants reported deviating from their primary approach in some cases.

### *Scaffolders*

Six participants (P01, P07, P09, P10, P17, P18) primarily used LLM-generated interpretations during the framing phase of clinical sensemaking. These participants often entered complete patient information into LLMs and used its interpretation as the initial frame of the clinical problem.

*Yeah, so the **first thing I always go to is [the LLM]**. I have a patient who's this year old, significant and past medical history of this, presenting with this, can you give me a differential?* - P07

*I would use [the LLM] to create a broad differential so that I would know what my next steps should be. - P10*

Scaffolders frequently described LLMs as “training wheels” that help them navigate complex patients and believe LLM use positively affects their clinical reasoning development.

*I would say [the LLM] helps my reasoning skills… maybe I missed something or maybe something is wrong with my reasoning, having that correction after I made a mistake is how I learn.* - P07

*My illness scripts aren’t developed like a licensed physician and **so learning about the different differentials that it could possibly be [from the LLM] could help me start adding to my scripts** so I can have a broader differential when I see a certain presenting symptom and be more confident.* - P01

### *Delayers*

Seven participants (P03, P04, P05, P14, P15, P16, P19) waited to use LLM-generated interpretations until the inquiry and action phases. These participants used LLM-generated interpretations to verify, challenge, or expand their own initial reasoning.

***I try to get as far as I can with what I know**, and then if I don’t have everything let me go a little bit further, that's when I will implement AI.* - P15

***Usually the way I create my differential and plan, at least taking a shot at it myself, and then** checking with [the LLM]. For example, what are the possible differentials **and then just see what AI comes with, and compare it against mine.*** - P03

Delayers expressed mixed beliefs about if LLM use positively or negatively affects their clinical reasoning development.

*It's obviously helpful, and it's useful, and it's quick... It has a lot of good benefits. I am leaning towards concern just because it'll be easier to not think through things as detailed[ly] and as thoroughly as you should by yourself before going to an AI. **So it's a little concerning, but I also understand the benefits, and I use it, and it has benefited me.*** - P14

***Yeah, I definitely feel like it is helpful, but you have to be very careful with how much you rely on it. You can't cross the line and overrely on it to do everything for you as a clinician**. Because then ultimately what if you're in a situation where there's a power outage, and you have nothing but yourself. How are you going to be an effective clinician?* - P16

### *Avoiders*

Seven participants (P02, P06, P08, P11, P12, P13, P20) did not use LLM-generated interpretations in any clinical sensemaking phases. Some avoiders did not use LLMs at all, and if they did they restricted usage to information retrieval tasks such as to clarify familiar concepts, medications, or guidelines.

***I haven't used it**… For a number of reasons, but the… probably most important in a clinical scenario is that I don't trust the way that AI is motivated to find you an answer for your question. - P02*

***The question that I'm asking [the LLM] is trying to figure out what's going on with the patient, and I don't want it to give me an answer.** I didn't put my whole patient case in there. I'm just asking what does this medication do?* - P20

These participants prioritized independent reasoning development and believe LLMs negatively affect their clinical reasoning development.

***I think if you’re over-relying on AI as a trainee, it can weaken your reasoning and reporting skills**… **I assign my worth as a provider to what I can do independently before I turn to a tool.** - P06*

*It’s like when you were in middle school you had to show your work…. **AI flattens the knowledge in a way that sacrifices the overall quality of our learning.*** - P11

Although Scaffolders (denoted by S), Delayers (denoted by D), and Avoiders (denoted by A) differed in when and whether they used LLMs during clinical sensemaking, the key distinction between groups was whether LLM-generated interpretations influenced the initial framing of the clinical problem. These findings suggest that medical students' usage types allow for self-regulation of the role of LLMs in learning. Instead of just representing simple differences in usage of LLM-generated interpretations, the typology of Scaffolders, Delayers, and Avoiders appears to reflect different approaches to managing the extent to which LLM-generated interpretations influence students’ clinical reasoning processes. The final typology can be found below and in Table 2. with exemplar quotes. To make it more apparent how these usage types differ, (Fig. 2) gives an applied example of how each usage type would engage with a suspected pulmonary embolism clinical case, based on patterns of LLM use reported by participants in our study.

**Table 2**. Participant Usage Type Classification with Exemplar Quotes

| Type | Participant IDs | Description | Exemplary Quote |
| --- | --- | --- | --- |
| Scaffolder | P01, P07, P09, P10, P17, P18 | Uses LLM-generated interpretations **early** to get a starting point in clinical reasoning processes (during framing) | *Yeah, so the **first thing I always go to is [the LLM]**. I have a patient who's this year old, significant and past medical history of this, presenting with this, can you give me a differential?* - P07<br><br>*So I plugged that [HPI] in, and I said given all that history that I provided **where would you start?** What would be the primary thing to do?* - P09<br><br>*I would use [the LLM] to create a broad differential so that I would know what my next steps should be. - P10*<br><br>*I'm typing into the LLM the entire patient history and asking it “can you get me a differential?* - P17 |
| Delayer | P03, P04, P05, P14, P15, P16, P19 | Thinks independently before using LLM-generated interpretations in the inquiry or action phases to verify or expand their thinking | ***Usually the way I create my differential and plan, at least taking a shot at it myself, and then** checking with [the LLM]. For example, What are the possible differentials **and then just see what AI comes with, and compare it against mine.** - P03*<br><br>*I'd say yeah, to get a starting point. If I already have something in my head, For example, **If I think it’s probably a stroke. And then, [LLM] can give me other random stuff that I wouldn't have thought about either.** And I can look into that later through UpToDate or other resources.* - P05 |
| | | | ***I didn't initially use any tools while I was thinking by myself.*** *After I talked to the resident and I had a more narrow idea of what could be going on, I looked up one or two things on [the LLM].* - P14<br><br>***I try to get as far as I can with what I know****, and then if I don’t have everything let me go a little bit further, that's when I will implement AI.*- P15 |
| Avoider | P02, P06, P08, P11, P12, P13, P20 | Avoids using LLM-generated interpretations in any clinical sensemaking phases, may ask LLM for definitions or guidelines | ***I haven't used it.*** *… For a number of reasons, but the… probably most important in a clinical scenario is that I don't trust the way that AI is motivated to find you an answer for your question.* - P02<br><br>***I don't use a whole lot of LLMs*** *mostly because I think those calls are above my pay grade if I'm turning to those tools.* - P06<br><br>**[My goal of Using AI]** ***Familiarizing myself with the foundational guidelines***. - P08<br><br>***The question that I'm asking [the LLM] is trying to figure out what's going on with the patient, and I don't want it to give me an answer.*** *I didn't put my whole patient case in there. I'm just asking what does this medication do?* - P20 |

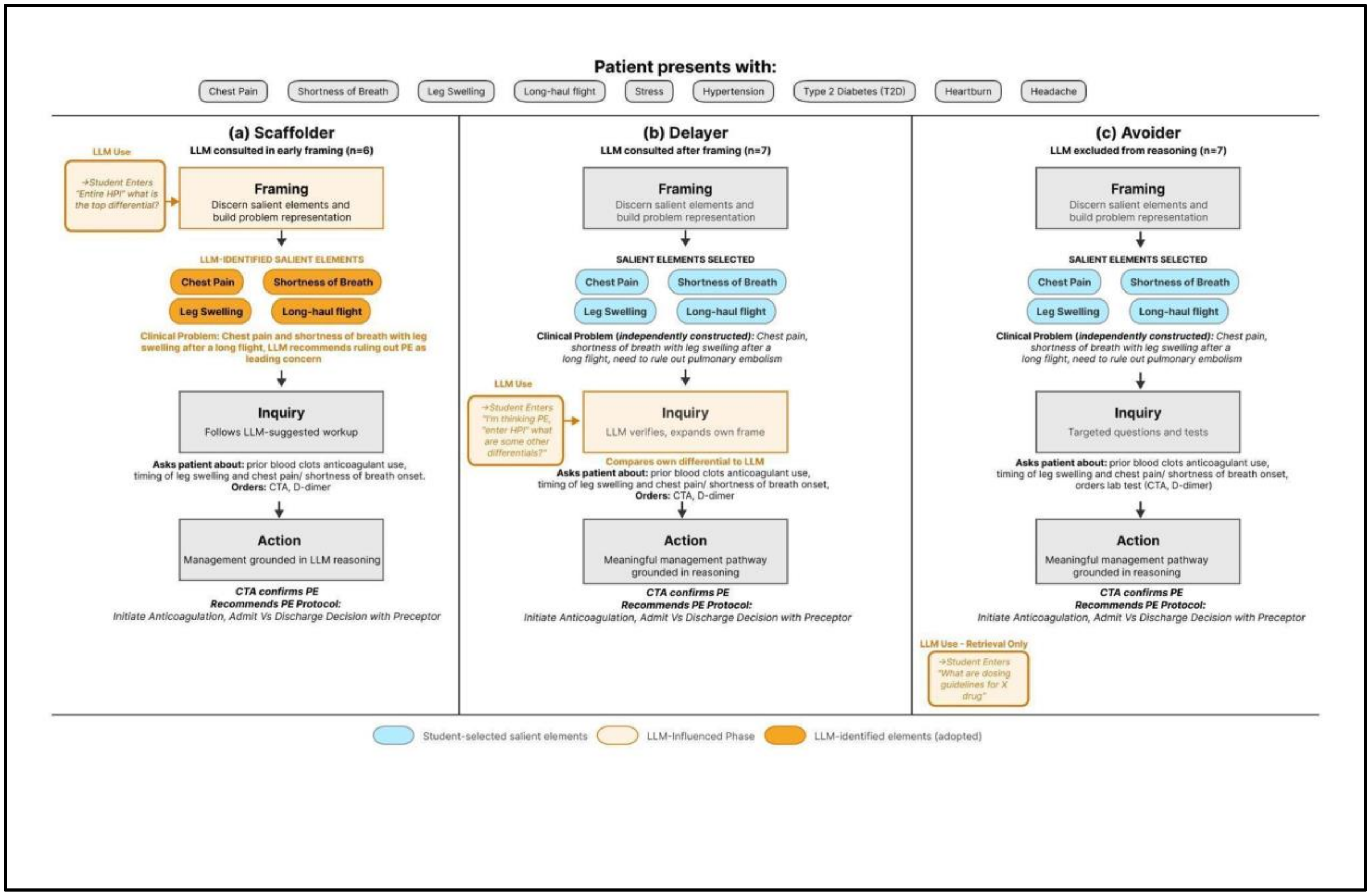

**Figure 2. LLM usage typologies illustrated using an applied clinical case (pulmonary embolism - PE).** Each column represents a usage type identified across participants. **(a) Scaffolders** (n=6) use LLM-generated interpretations early in framing or before constructing an independent problem representation, allowing LLMs to determine which clinical elements are salient and how the case is framed. **(b) Delayers** (n=7) first construct an independent problem representation during framing, then use LLM-generated interpretations during inquiry or action (not shown) to verify or expand their reasoning. **(c) Avoiders** (n=7) exclude LLMs from clinical reasoning entirely, restricting use to information retrieval if used at all. Phases directly influenced by LLMs are shown in amber. Blue tags indicate student-selected salient elements; orange tags indicate LLM-identified elements adopted by the student. It is important to note that downstream phases may be influenced by upstream LLM use, and this figure is meant to capture the first phase in which LLM-generated interpretations were incorporated into clinical sensemaking.

## Usage Typologies as Individual Choices

The perspective around LLM use varied substantially across participants’ home institutions and to the clinical team that formed the basis for reflection. Some institutions and teams actively endorsed LLM use in clinical reasoning (LLM-endorsing), while others discouraged or stigmatized it (LLM-stigmatizing). This variation occurred unevenly within the same institution as participants reported that different teams or subspecialties held markedly different perspectives regarding LLM acceptability.

We found there was no association between participant usage type and their home institution’s LLM acceptability (LLM-endorsing, LLM-stigmatizing). Scaffolders, Delayers, and Avoiders appeared across both LLM-endorsing and LLM-stigmatizing environments. Notably, despite their institutions being LLM-endorsing P11 (A), P12 (A), and P13 (A) reported being Avoiders, further demonstrating that institution and clinical team perspectives do not solely determine usage strategy choice.

Moreover, predominant usage types were reported to be stable as participants progressed through clinical clerkships and encountered varying team perspectives. For example, some Scaffolders reported using LLMs during framing even when their clerkship team had an LLM-stigmatizing culture (P09, P10). Some Delayers maintained their approach regardless of whether their clinical teams were LLM-endorsing or LLM-stigmatizing (P03, P14, P15, P19).

Interestingly, significant negative experiences could substantially shift usage types. P04 (D) reported initially exhibited scaffolder behavior but became more cautious after realizing that relying on the LLM was "easy and addictive," leading them to adopt delayer behaviors. Similarly, P13 (A) shifted away from being a Scaffolder to Avoider after receiving criticism from a resident for presenting an incorrect LLM-generated recommendation. These patterns suggest that while the perspective of supervisors may modulate whether students openly disclose their LLM use, students' core usage types may reflect individual beliefs and values and can shift based on consequential experiences with the tools themselves.

## Mechanisms of Perceived LLM Influence on Clinical Reasoning

Our analysis revealed two distinct mechanisms for how participants perceived LLM-generated interpretations influenced their clinical reasoning development, which we term framing substitution and proxy confidence. Framing substitution describes the process in which a user adopts an LLM-generated interpretation of a clinical case in place of their initial problem formulation, thereby depriving themselves of a potential learning opportunity. Proxy confidence refers to appearing knowledgeable about or confident in presenting LLM-generated interpretations despite lacking equivalent independent understanding. Each usage type had different levels of susceptibility to these mechanisms. However, participants’ accounts suggested that the operation of these mechanisms varied with evaluation culture and specialty-specific demands. Table 3. defines each construct and presents the empirical indicators and illustrative quotations through which it was identified in participants’ accounts. Illustrative examples of their analytic derivation are provided in Supplementary Table 1. We explore each mechanism below alongside the conditions that were perceived to modulate them.

**Table 3**. Operational definitions and empirical indicators of framing substitution and proxy confidence

| Construct | Definition | Empirical Indicators | Illustrative Quotations |
| --- | --- | --- | --- |
| Framing Substitution | A process in which an LLM-generated interpretation of a clinical situation (i.e., explanations of clinical findings, differential diagnoses, and management recommendations) becomes the learner’s initial frame for understanding a clinical problem, preceding or displacing independent problem framing. | ● Consulting an LLM before independently developing a problem representation or differential diagnosis<br>● Adopting an LLM-generated differential as the starting point for subsequent reasoning<br>● Turning to the LLM early when a case feels complex or time is limited<br>● Recognizing that allowing the LLM to establish the initial frame may constrain reasoning or learning | So I plugged that [HPI] in, and I said given all that history that I provided where would you start? What would be the primary thing to do? - P09 (S)<br><br>I tried to use my knowledge but the patient was too complex, so that's when I turned to [the LLM]. P17 (S)<br><br>It’s like when you were in middle school you had to show your work…. AI flattens the knowledge in a way that sacrifices the overall quality of our learning. - P11 (A)<br><br>I think the perception is this is a tool that we are all cautiously using to increase our confidence, but we all know that it can lead you in the wrong direction - P13 (A) |
| Proxy Confidence | A state in which LLM-generated information is presented with confidence that exceeds an individual's independent understanding of it. | ● Reporting increased confidence after receiving an LLM response<br>● Feeling prepared to present information without fully understanding or independently verifying it<br>● Deriving confidence from the apparent authority or completeness of the LLM response | AI can expose you to a level of information that you maybe shouldn't know, so when you present to have to answer questions about something you don't even know about - P04 (D)<br><br>You just plug it into [the LLM] instead of spending your limited study time reading up on a topic.. I know I would be a much better student and clinician if I had the time to dig deep but I don’t necessarily make time - P11 (A)<br><br>I've been burned by [LLMs]. I present evidence it gave me, but then looked at the |
| | | • Struggling to explain or defend the information when questioned in real time | studies and the conclusions didn't align with what I said. - P16 (D)<br><br>In the beginning LLMs were 100% a performance tool. I'd leave a patient's room and immediately type into the LLM because my attending was around the corner asking for my presentation when my head was empty at that moment. - P17 (S) |

## *Framing Substitution*

Framing substitution emerged most prominently among Scaffolders. Some examples include:

***I would use [the LLM] to create a broad differential*** *so that I would know what should be my next steps.* - P10 (S)

***If you have a new patient*** *presenting and they haven’t been completely worked up yet, then,* ***using [the LLM] to start forming a plan or a differential is also helpful.*** *-* P18 (S)

*Yeah, so the* ***first thing I always go to is [the LLM]****. I have a patient who's this year old, significant and past medical history of this, presenting with this,* ***can you give me a differential?*** - P07 (S)

***So I plugged that [HPI] in****, and I said given all that history that I provided* ***where would you start?*** *What would be the primary thing to do?* - P09 (S)

These participants engaged in framing substitution by using LLMs to generate their initial differential or clinical frame, which some participants described as offloading the cognitive work of problem formulation and differential generation to the LLM.

*If we didn't have [the LLM], we would really have to think about each differential super hard. When you can just feed it into a large language model, and it can just give you the differentials, and you can look into each one. It makes it much faster, so you provide care faster and hopefully patient outcomes get better - P07(S)*

The LLMs differential became their differential, and thus the frame through which they understood the case and conducted subsequent clinical reasoning.

*I’m trying to figure out what is the most likely diagnosis* ***because that influences how we go about management****…. It’s nice to see how [the LLM] thinks through because it’s pulling in more common literature* - P18 (S)

***I definitely was going to order this after [the LLM] gave me an answer*** *and I'm going to recommend maybe this antibiotic to start off with.* - P09 (S)

Direct evidence of framing substitution was identified in accounts of seven participants - all six Scaffolders and one Delayer (P05). These accounts show that framing substitution was accompanied with instances where participants described LLMs influencing how they ask questions to the patient, what lab tests they wanted to order, and what things they prioritized in the reasoning process. The mechanism of framing substitution and potential outcomes become clearer when we examine a concrete case. (Fig. 3) traces how a hypothetical student engages in framing substitution (grounded from participants' experiences) while reasoning through a case that is later confirmed to have a clinical diagnosis of pulmonary embolism.

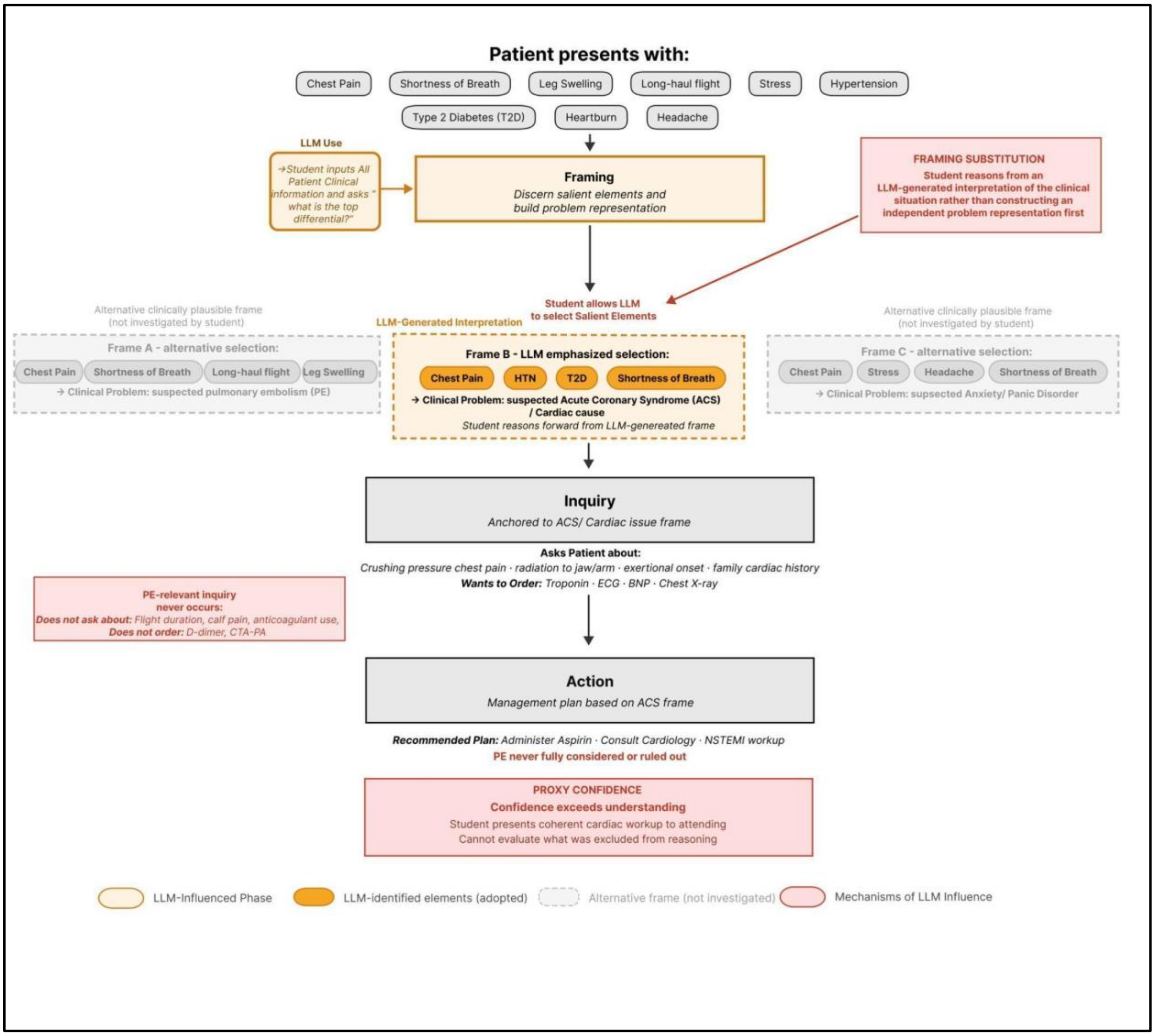

**Figure 3. Framing Substitution - Mechanism and Potential Consequences.** This figure traces how a hypothetical student engages in framing substitution while clinically reasoning about a suspected pulmonary embolism case. The student inputs complete patient information into an LLM and adopts its interpretation as their starting frame. The LLM identifies chest pain, hypertension, and Type 2 diabetes as most salient, generating a differential centered on acute coronary syndrome (ACS). This frame constrains subsequent inquiry and action phases, resulting in management aligned with the ACS diagnosis rather than the correct diagnosis of pulmonary embolism. The figure illustrates both framing substitution (student adoption of the LLM frame) and proxy confidence (the student presenting this reasoning confidently despite lacking equivalent independent understanding).

The hypothetical student begins by entering all the patient information into the LLM and uses its interpretation as their starting frame. The LLM identifies chest pain, hypertension, and type II diabetes as the most salient elements, generating and emphasizing a differential centered on acute coronary syndrome. This frame then constrains which elements the student identifies as salient in the subsequent phases. During inquiry, the student asks about features aligned with the LLM’s frame (crushing-pressure chest pain, radiating pain, cardiac risk factors) rather than exploring alternative explanations. In the action phase, the student’s management plan (ordering troponin, EKG, and NSTEMI workup) is directly from the LLM-generated frame. Notably, the clinically correct diagnosis of pulmonary embolism and other clinically plausible frames (i.e., anxiety/panic disorder) were never fully considered and ruled out. As a result, the student has missed out on the learning that accompanies thinking through a clinical problem independently before being offered a set of potential solutions.

A potential outcome of framing substitution is a student whose clinical reasoning is biased by an LLM-generated frame. Importantly, because LLM output is generally coherent and fluent regardless of accuracy, the student can present this clinical case fluently and coherently to an attending. However, they may lack the independent understanding of alternative diagnoses or why the LLM prioritized certain features over others. This discrepancy of appearing competent in presenting LLM-generated interpretations while lacking equivalent independent understanding characterizes the second mechanism, proxy confidence.

### *Proxy Confidence*

Proxy confidence describes situations where participants appeared confident and knowledgeable in presenting LLM-generated interpretations, yet lacked independent understanding of the underlying reasoning. This manifested by participants frequently describing increased confidence after consulting LLMs when preparing presentations or interacting with supervisors.

***In the beginning LLMs were 100% a performance tool.*** *I'd leave a patient's room and immediately type into the LLM because my attending was around the corner asking for my presentation when my head was empty at that moment. - P17 (S)*

***LLMs increase my confidence in my presentation.*** *Attendings have even complimented me on how cohesive it was versus other students.* - P19 (D)

***I think it's such a short-term gain.*** *In the moment, I* ***won't have performance anxiety with my attending.*** *Maybe I'll give something interesting to the attending and they applaud me for it. So it feels like a brief dopamine hit, but then I think in the long term, it's still just shame.* ***It feels like you just short-cutted your way through med school.*** - P04 (D)

*I feel like the hardest part as a trainee is knowing where to start to build your clinical knowledge, but **I think being able to be directed in the right way [by LLMs]**... I feel I've been able to increase my clinical knowledge a lot more.* - P18 (S)

However, this increased confidence frequently exceeded their independent understanding of the underlying reasoning.

***I've been burned by [LLMs].** I present evidence it gave me, but then looked at the studies and the **conclusions didn't align with what I said.*** - P16 (D)

*If I have to do a presentation in 2 minutes, I’ll have [the LLM] give me an article, I read the abstract real fast, see if it applies, and ask whether my patient fits the population being studied…. Typically, an attending is not going to ask many more questions after that.* - P17 (S)

*I haven’t found my confidence in clinical care. **[The LLM] helps me circumvent questions that I would otherwise have to ask my attending or preceptor**.* - P15 (D)

Rather than independently validating and understanding the reasoning underlying LLM-generated interpretations, participants sometimes prioritized evaluating whether those outputs appeared plausible enough to present to their supervisors. Participants could present LLM-generated interpretations to supervisors, and receive affirmation for doing so, without possessing the accompanying depth of understanding.

## Framing Substitution Across Usage Types

Since Scaffolders used LLM-generated interpretations in the framing phase, they reported engaging in framing substitution almost any time they used the tool. For Delayers, the occurrence of framing substitution and its perceived effects were contingent upon if their initial frame was incomplete or uncertain before consulting the LLM:

***I had my perception of the most troublesome problem that a patient was having**, but when I looked it up **[the LLM] said that you should want to rule out the worst things first.** I wasn't thinking about it like that* - P19 (D)

*I'd say AI definitely influences me, a reasonable amount, but **if I already have a lot of the cognitive processing done then I'd say I'd be less influenced*** - P16 (D)

Even though their strategy was designed to delay LLM input until after framing, weak or uncertain frames sometimes left them open to LLM influence.

Avoiders, however, had a different approach entirely. Since they never asked LLMs to generate an interpretation of a case, they avoided framing substitution altogether. Notably, many avoiders characterized framing substitution without naming it.

*There's already a layer of bias that comes into the prompt. The user is discerning what is clinically relevant. If somebody's using it to answer a clinical question, they are already picking what they think is clinically relevant as what to include in their prompt, and there might be other pieces of information about the scenario that are not being given* - P02 (A)

This awareness of how prompts shape LLM outputs suggests that many Avoiders understood that an LLM-generated interpretation could adjust their own frame, including to an incorrect one.

*I probably would have thought a little differently if I used LLMs early in clinical training because if I got used to [the LLM] and how it presented information,* ***my brain would have started to digest information the same way it's being presented to me through the AI tool.*** - P20 (A)

Avoiders showed awareness that these tools can mimic reasoning and may influence how they think about the current clinical situation and subsequent ones. Together, these accounts reveal that the typology of Scaffolders, Delayers, and Avoiders is also fundamentally organized by their engagement with framing substitution. Scaffolders report being receptive to it, Delayers attempt to manage their vulnerability to it, and Avoiders typically refuse it.

## Conditions Linked to Framing Substitution and Proxy Confidence

While it appears participants deliberately chose their predominant usage type to regulate LLMs’ influence on their clinical reasoning development, the extent to which they engaged in framing substitution and proxy confidence appeared to be shaped by contextual demands. Evaluation culture and specialty-specific complexity were linked to the occurrence of both mechanisms.

### *Evaluation Pressure*

Participants frequently described how clerkship evaluation demands created pressure that made using LLM-generated interpretations more attractive. One participant’s account reveals this dynamic:

***Most of the time, [the LLM] is correct. So we've started to view it as sort of this authoritative body. Then you're in a situation where you're gonna get evaluated. And you want to do as well as you can, so you sort of take [the LLMs] word for what it is.*** - P03 (D).

Under evaluation pressure, the LLM's interpretation went from being an additional piece of information to appearing authoritative. These conditions appeared to influence a participant’s likelihood to engage in framing substitution. One participant similarly described how evaluation anxiety made using LLM-generated interpretations appealing:

*It's like a weird power dynamic. As a med student, you still feel like you have to prove yourself. [the LLM] seems like a shortcut… and you don’t want to admit that you’re using it when you’re being evaluated.* - P10 (S)

Evaluation pressure also appeared to be linked to participants’ disclosure of their LLM usage to supervisors. One participant described how some people feel pressured to deliberately reframe the way they present AI-sourced information to appear more favorable to their attending:

*I think reading the paper actually shows you’re willing to look up the literature and is viewed favorably.. So most medical students that do use [the LLM] really don’t say anything to the attending, they just use it, and then they’ll present what they find.* - P01 (S)

Another participant expanded on how an attending's negative perception of AI can modulate revealing LLM usage:

*Some physicians don’t think that highly of AI, or they could think it’s cheating.. So I want to make sure if I did use this information that I can find it somewhere else and cite the original text - P20 (A)*

The pressure to demonstrate competence made engaging in framing substitution attractive, creating the conditions for proxy confidence to emerge. Another participant articulated the trade-off of using LLMs explicitly:

***The information I learned would be better if I really just put myself out there and said what my thought process was. I could say the dumb things out loud,*** *and the attending corrects me, versus going to [the LLM], having that as a little crutch. I don't want to be embarrassed. I want to make sure I know everything before going to talk to the attending.* - P17 (S)

Here, the desire to avoid embarrassment and demonstrate preparedness overrides the recognition that independent reasoning may produce deeper learning. Some participants reported the LLM became a tool to protect against the vulnerability of thinking aloud.

Together these accounts show that under evaluation pressure, students faced competing demands: demonstrate competence quickly or think independently. Time constraints and performance anxiety made adopting LLM-generated interpretations as the initial frame appealing. The desire to appear competent made presenting those frames confidently attractive. Participants see the value that independent reasoning provides for their learning, yet our findings suggest immediate evaluation pressure may induce both framing substitution and proxy confidence.

### *Clinical Complexity*

Similarly, specialty-specific demands were linked with instances of framing substitution and proxy confidence. Participants reported using LLM-generated interpretations in clinical contexts characterized by high complexity and unfamiliarity, such as Internal Medicine. One participant described the challenge:

*In Internal Medicine, patients often have multiple conditions that make it difficult to disentangle expected lab or management patterns.* - P16 (D)

Another participant similarly noted the prevalence:

*The most I heard about people using it was in Internal Medicine. Which makes sense, they deal with everything and anything, so I understand why they have to do it. I also found it really helpful then.* - P05 (D)

In such contexts, the cognitive load of independent framing was substantial, and participants described feeling more inclined to rely on LLM-generated interpretations to frame the clinical problem. Conversely, in specialties with more narrow foci, where the perceived spectrum of disease is more limited, such as Obstetrics and Gynecology, Pediatrics, and Surgery, participants reported less LLM use and less vulnerability to framing substitution. One participant articulated this distinction:

*For pediatrics and OB/GYN, I didn't really use it as much because there are only so many diseases and conditions associated with children and pregnancy, but for Internal Medicine, I'm using it a lot. Especially for infectious diseases because a lot is based on pharmacotherapy, so I felt like I needed the LLM to understand medication management.* - P19 (D)

Importantly, specialty-specific demands did not appear to change participants' predominant usage type. Scaffolders, Delayers, and Avoiders reported maintaining their primary characteristic approaches across all clinical rotations. However, clinical complexity seemed to modulate the extent to which Scaffolders and Delayers found framing substitution enticing. Clinical environments characterized by complex patients like Internal Medicine created conditions where many participants reported that adopting LLM-generated interpretations felt particularly necessary or justified.

It is important to note that Avoiders explicitly acknowledged experiencing pressure to use LLMs in complex cases, yet maintained their avoidance strategy. One participant described this tension:

***I've been told multiple times that I'm being left behind by not using AI tools,*** *that if I don't learn how to use them now, I'm just gonna be behind later. There's more push for adoption and it's a positive reinforcing thing. I* ***hear that as my peers use it, they start cognitively offloading in a way that makes them want to use it more***. - P02 (A)

Despite these pressures, Avoiders remained firm in their decision:

*I don't use a lot of LLMs mostly because I think those calls are above my pay grade. I* ***don't think you necessarily need to turn to the LLM for a patient who comes in undifferentiated because there are so many boxes you have to check yourself before it warrants turning to the LLM for assistance.*** - P06 (A)

These accounts demonstrate that while highly complex patients seemed to increase vulnerability to framing substitution and proxy confidence for some participants, it did not always override individual usage type choice. Even under substantial pressure from peers and environmental demand, avoiders persisted in their strategy. This serves as further evidence that while usage types may represent individual choices to modulate LLMs influence on clinical reasoning development, some of these approaches can be broken down by contextual factors.

## Shared Understanding and Concerns

Despite their different approaches to using LLMs, participants across all three groups expressed awareness of the cognitive risks of using LLM-generated interpretations in their clinical reasoning and expressed concern about long-term effects on clinical reasoning development.

*I think there's a wrong way to use AI, especially if you use it too early in training, because you don't develop illness scripts.* - P01 (S)

*It's a shortcut that probably shouldn't exist.* - P04 (D)

*My learning and reasoning would be hindered if I can't work it out myself. I need to know why is this problem number one on my list? Why is this happening?* - P08 (A)

Across all three usage types, participants frequently described overreliance, cognitive outsourcing, and loss of independent reasoning as potential risks. Notably, almost all participants reported wanting to use LLMs less as their training progressed. This suggests that many of our participants recognize that while these tools offered immediate benefits, sustained reliance on them may threaten long-term clinical reasoning development.

We are observing the first generation of medical students developing clinical reasoning in the presence of coherent, accessible LLM-generated interpretations of clinical cases at scale. Our work identifies two mechanisms through which medical students report LLMs influencing clinical reasoning development, framing substitution and proxy confidence. Framing substitution offers a potential explanation as to how never-skilling and mis-skilling may emerge. By allowing LLMs to perform the cognitive work of problem formulation, students may fail to develop independent illness scripts. Proxy confidence appeared when participants described presenting LLM-generated interpretations confidently, sometimes receiving institutional reward, while masking underlying knowledge gaps. Over time, this could produce what prior work has termed “false proficiency”[5]: performance that appears adequate with AI assistance but does not reflect independent understanding. Evaluation pressure and clinical complexity were perceived to increase vulnerability to these mechanisms across usage types, which suggests the susceptibility to these mechanisms may not be just individual choices but responses to contextual demands as well.

Our findings are essential because current evaluations of LLM tools focus on diagnostic accuracy and decision quality, overlooking potential changes in how trainees develop clinical reasoning. As institutions contemplate LLM integration, evidence-based guidance is urgently needed. This guidance should consider addressing curriculum design (when and how to introduce LLMs), institutional norms (what constitutes appropriate use), and LLM design (interfaces that augment rather than replace independent thinking). Our findings provide an empirical foundation for developing this guidance.

# Discussion

Absent a standardized framework for the use of LLMs in medical education, our data suggests current medical students are actively self-regulating the impact LLMs have on their clinical reasoning development during clinical clerkships. Participants’ accounts suggest that differences in when Scaffolders, Delayers, and Avoiders use LLMs could contribute to divergent clinical reasoning development, a possibility that longitudinal work would need to confirm. We identify two mechanisms, framing substitution and proxy confidence, that characterize how medical students report LLMs influencing their clinical reasoning development. Our empirical findings serve as a basis for how theoretical concerns regarding mis-skilling, never-skilling, and false proficiency may emerge in everyday clinical training environments. Longitudinal observation and performance-based confirmation are needed to further evaluate these tools’ impact on clinical reasoning development and whether these concerns are actual outcomes rather than plausible risks suggested by our qualitative findings.

Framing substitution occurs when students allow LLMs to determine which features are most salient in a clinical case, which some participants described as shaping how they understand the clinical problem and construct problem representations. Illness scripts are essential cognitive structures that allow clinicians to integrate new information with existing knowledge and recognize clinical patterns [20]. Rather than independently constructing illness scripts, participants described adopting LLM-generated ones for subsequent reasoning and decision-making. This may have implications for long-term clinical reasoning development.

Prior work has theorized concepts such as never-skilling (failure to ever develop independent framing ability because AI performs this work from the start of training) and mis-skilling (uncritically internalizing an AI’s errors as correct knowledge) [5]. Our findings suggest a potential mechanism through which these phenomena may actually emerge in the context of LLMs: framing substitution. When students consistently adopt LLM-generated interpretations of a case, they may bypass the essential cognitive work of independent problem formulation. Over time, this may prevent the development of robust, independently-constructed problem representations, which are the foundation of clinical expertise.

We differentiate framing substitution from related cognitive phenomena, including overreliance, anchoring bias, and automation bias, as well as previously theorized constructs such as never-skilling and mis-skilling in Table 4. Framing substitution is a process-oriented mechanism, distinct from these related constructs in its specified timing (the initial framing stage) and object (a problem representation, rather than a discrete recommendation or decisions). Importantly, framing substitution happens before an answer exists to be biased, meaning it may be shaping students' clinical reasoning thought patterns. Naming this mechanism allows it to be identified and studied prior to any outcome-based metric or judgment and positions it as a variable to assess in relation to downstream outcomes such as diagnostic accuracy, decision quality or theoretical constructs of never-skilling and mis-skilling. Framing substitution clarifies that LLMs may be changing not only how clinical information is retrieved, but how salient elements are identified and assembled into a clinical problem. This distinction, between information retrieval and problem formulation, is central to what framing substitution captures and warrants further investigation into its long-term effects as LLMs become further integrated into clinical training.

**Table 4.** Distinguishing framing substitution from related cognitive and theoretical constructs

| Construct | Definition | Comparing and Contrasting |
| --- | --- | --- |
| **Overreliance** | **Overreliance** is typically defined as the acceptance of an AI system output when it is incorrect, or delegation of decision to an AI system when it is inappropriate to do so.[21,22] | ● **Framing substitution** simply describes adopting an LLM-generated frame at the beginning of reasoning, independent of whether that adoption is later judged beneficial or harmful.<br>● Whether a given instance of framing substitution constitutes overreliance depends on an external, outcome-based judgment, which our retrospective, self-report data cannot establish. |
| **Anchoring Bias** | **Anchoring bias** describes fixation on the first piece of information encountered, and resistance to revising that impression despite new evidence.[23] | ● **Framing substitution** describes only the initial adoption of an LLM-generated frame.<br>● Whether that adoption becomes anchoring depends on a later question, whether the student remains open to revising the frame as new information emerges. |
| **Automation Bias** | **Automation bias** describes a tendency to defer to automated outputs at the expense of independently gathering or weighing other available evidence. This deference is impacted by trust and confidence in the system output [24] | ● **Automation bias** describes deference to a system output in a judgment the clinician is already making where **framing substitution** occurs earlier, before an answer exists to be deferred to, and concerns the representation that determines what is being judged at all. |
| **Never-Skilling** | **Never-skilling** is a theorized long-term outcome: failure to ever develop independent framing ability because AI performs this work from the start of training [5]. | ● **Framing substitution** is a case-level instance of adopting an LLM’s frame<br>● Framing substitution is a potential mechanism of how never-skilling could emerge. If a student consistently engages in framing substitution they may not develop the ability to independently frame some clinical situations. |
| **Mis-Skilling** | **Mis-skilling** is a theorized long-term outcome: uncritically internalizing an AI's errors as correct knowledge [5]. | ● **Framing substitution** is a case-level instance of adopting an LLM’s frame<br>● Framing substitution is a potential mechanism by which mis-skilling could occur, if the way a student frames a problem is incorrect and adopted repeatedly without correction. |

Notably, framing substitution was not confined to Scaffolders in our sample. Evaluation pressure and clinical complexity appeared to create conditions where even Delayers become vulnerable to this mechanism. When facing time constraints and performance anxiety, delayers' weak or uncertain frames were described as more susceptible to LLM influence. Similarly, in high-complexity specialties like Internal Medicine, students described the cognitive load of independent framing as substantial enough that they felt inclined to rely on LLM-generated interpretations. This suggests that the risk of never-skilling and mis-skilling may extend beyond students who deliberately scaffold with LLMs. The variance in how students encounter these conditions that are associated with framing substitution (i.e., evaluation culture, specialty specific demands) may produce differential long-term outcomes for problem representation development across a class of medical students. This may create differential reasoning development outcomes across subspecialties.

It is also worth considering that LLM use may shape reasoning through formulating a case description for an AI system. Recent work suggests that the quality and completeness of a symptom description may shift depending on whether the intended audience is a human or AI system [25]. Within this context, the prompt itself may alter what salient elements are selected or the framing of the information before any AI-generated interaction is returned. If this effect occurs amongst medical students composing prompts for their clinical cases, it would suggest that there is an additional upstream pathway through which LLM use may affect clinical reasoning development, independent of framing substitution. Our study did not capture how students constructed their prompts, and future work directly examining this earlier stage of interaction would be a valuable complement to our present findings.

Overreliance is concerned with inappropriate dependence on automated recommendations [21,22,24]. In contrast, proxy confidence describes a mismatch between the confidence with which students present LLM-generated interpretations and their independent understanding of the underlying reasoning. In this qualitative study we saw that proxy confidence can be invisible both to the student and to supervisors in the moment. Participants could present LLM-generated interpretations of a case fluently and coherently, receiving affirmation and even praise for their presentations, without possessing the depth of understanding that typically accompanies such a confident presentation. This describes what prior literature theorizes as false proficiency: a transient state in which AI-assisted reasoning appears adequate during training but masks underlying knowledge gaps [5]. Participants who displayed proxy confidence often described their own experience in terms consistent with false proficiency. However, further investigation is needed to determine whether these instances reflect broader generalized knowledge gaps (the kind that would be detectable through independent evaluations) or the situational difficulty of navigating an unfamiliar or complex case.

Proxy confidence is also distinct from impression management, a well-established construct describing deliberate self-presentation strategies used to control how others perceive oneself [26,27]. While impression management typically requires conscious awareness of curating a performance, proxy confidence as we observed did not always require deliberate awareness. Participants often appeared to genuinely believe in the fluency and accuracy of their LLM-derived presentations, with the mismatch between confidence and understanding emerging as an unintended byproduct of LLM use rather than a strategic choice.

Our findings reveal that evaluation culture may contribute to proxy confidence. Under time pressure and performance anxiety, students recognize that LLMs allow them to appear competent: to present a polished differential diagnosis, to offer evidence-based recommendations, and to avoid the vulnerability of thinking aloud. Participants reported the need to demonstrate clinical competence to supervisors made using LLM-generated interpretations and succumbing to proxy confidence attractive. As reported in our data, supervisors may reward this behavior by complimenting students on cohesive presentations without detecting that the coherence was derived from the LLM rather than independent reasoning. This creates a perverse incentive structure: the mechanisms that may impact long-term reasoning development are those that are likely to be rewarded in the moment.

Students reported navigating this landscape on their own. Almost no institutional guidance exists regarding when, how, or whether to use LLMs during clinical clerkships for clinical reasoning development. There is a lack of standards defining acceptable versus risky use of LLMs in clinical clerkships. In this absence, we saw students self-regulate LLM use through distinct usage types that appeared to be heavily informed by their own beliefs and experiences.

Our findings reveal that students are concerned with using these tools during a critical developmental period in their medical training. Almost all participants stated they want to use LLMs less or not at all as their clinical training progresses. All participants requested guidance on how to use these tools responsibly. Some participants' accounts suggest that evaluation pressure may also shape how and whether students disclose LLM use to supervisors. If evaluation pressure contributes to concealment, institutions relying on self-reported usage patterns may only be capturing what students are willing to disclose rather than actual practice. This tension warrants further investigation of how institutional norms may be hindering authentic LLM use disclosure. Institutions relying on self-report alone may not have a full gauge on how these tools are being integrated into clinical training. Our data suggests that students recognize the tension between immediate performance benefits and long-term reasoning development, but they lack the guidance to navigate it.

The integration of LLMs into clinical training may benefit from a deliberate institutional response. While our qualitative findings cannot establish the downstream effects of these interventions, they suggest several directions warranting further consideration for curriculum design, AI tool development, and institutional policy.

Medical schools should consider establishing baseline norms regarding appropriate use during clinical clerkships. These could distinguish between augmentation (using LLMs to verify, challenge, or expand independent reasoning) and substitution (allowing LLMs to replace problem formulation). These standards could also specify when in the course of the clinical reasoning process it may be appropriate to use an LLM. Standards would ideally be visible to students, residents, fellows, and attending physicians.

Students may benefit from explicit instruction on LLM use calibrated to their developmental stage. Early in training, students might be guided toward delaying strategies (thinking independently first, then consulting LLMs). As clinical reasoning develops, students might safely engage in more scaffolding. Training could make visible the potential risks of framing substitution and proxy confidence. Future work should examine how different strategies affect students' clinical reasoning skills at different stages of training, to establish evidence-based guidance for LLM use in clinical education.

Current evaluations of LLMs focus on diagnostic accuracy and decision quality [8,11,12,15]. These metrics overlook a critical component for trainees: whether LLMs augment or replace the cognitive processes essential for developing clinical reasoning, and therefore may support or hinder the development of independent clinical reasoning skills. Medical education research could benefit from more learner-centered evaluations, examining long-term effects on medical knowledge acquisition, independent problem formulation, and clinical reasoning development.

High-stakes grading in clerkships may create an incentive structure that rewards proxy confidence and framing substitution. When clinical competence is assessed through traditional letter grades or numerical scoring, some students may rationally pursue strategies that make them appear competent in the moment, even at the cost of independent reasoning development. Programmatic assessment, by contrast, may remove the performance pressure that is associated with framing substitution and proxy confidence [28]. By decoupling evaluation from demonstrated competence in any single moment, this approach may incentivize learning over performance optimization [29]. Medical schools might consider exploring programmatic and other novel assessment approaches as curricular interventions to reduce the conditions that are associated with these mechanisms.

While clerkship assessment reform may reduce incentives to use LLMs for performance optimization, medical schools should also consider intentionally supporting the longitudinal development of how to use these tools. Some students are already privately modulating their LLM use, and medical schools could attempt to bring these decisions into the open by providing a psychologically safe learning environment. In this way educators can observe, discuss, and provide feedback on students’ AI-assisted reasoning. Longitudinal coaching may then help students move beyond a single dominant usage pattern toward more adaptive, context sensitive LLM use. The challenge is not whether future physicians will use LLMs and if they can provide value, but how medical education can prepare them to integrate these tools while continuing to develop independent clinical reasoning essential to safe, high quality care.

The human computer interaction (HCI) and design community has demonstrated that interface design substantially shapes how users interact with AI systems [22,30–33]. Current LLM interfaces present a uniform interaction: the user submits a query and receives an output. Our findings suggest that this design may plausibly facilitate framing substitution as students input a case, receive a differential diagnosis, and may adopt it as their frame with minimal investigation.

Alternative interface designs could support reasoning augmentation. Examples include (1) Prompt for independent framing first: Before allowing LLM consultation, interfaces could require students to articulate their own problem representation, explicitly making the framing process visible. (2) Comparative reasoning: Rather than presenting a single LLM-generated interpretation with ranked differentials, interfaces could present multiple plausible frames and nudge students to reflect about the differences. (3) Transparency about LLM reasoning: Making explicit which clinical features the LLM prioritized and why could help students detect when their reasoning diverges from the model's.

Our recommendations are contextualized in our results and rooted in current human-AI literature. These design directions warrant empirical testing in controlled comparisons of interface designs to determine if they reduce the potential negative consequences of framing substitution and proxy confidence in practice.

This study has important limitations. Our interviews were retrospective, with students recalling their most recent clinical encounter, introducing recall bias. Reflection on LLM usage and environmental influences is subject to self-report bias and social desirability effects. Member checking was not conducted; trustworthiness was instead supported through dual independent coding with adjudication by a third researcher. A prior professional relationship existed between a member of the research team and a subset of participants (7 of 20) prior to study commencement, which may have influenced these participants' candor or willingness to disclose certain behaviors or beliefs. Our sample spanned six geographically and institutionally diverse U.S. medical schools with varying LLM policies, which helped capture variation in institutional culture and clinical training environments. However, participants were recruited via snowball sampling through non-institutional peer networks (GroupMe), which may have introduced peer network homogeneity and self-selection. Participants connected through shared social or academic networks may hold more homogeneous attitudes toward LLM use than the broader population. Those willing to discuss their AI use with researchers may differ systematically from those who declined to participate or were not reached through this recruitment approach. However, our sample did include avoiders, who reported minimal or no LLM use, providing a partial internal point of contrast between users and non-users within the study itself. Given these recruitment characteristics and a sample size of 20, our findings are not intended to be representative of the broader population of U.S. medical students and should be interpreted as characterizing patterns observed within this sample. Future work should explore how generalizable these patterns are across medical education. We did not observe real-time clinical reasoning; framing substitution and proxy confidence are process-oriented proposed mechanisms inferred from participant accounts. The typology is descriptive and intended to characterize how students currently use these tools rather than prescriptive or exhaustive. It remains unclear from our retrospective data whether observed variation reflects contextual flexibility (exhibiting behavior of different usage types in different cases) versus temporal shifts in approach (changing usage type over the course of the clerkship phase). This distinction warrants further investigation. Participants who volunteered for this study may have held stronger views about LLM use than those who chose to not participate, potentially influencing the perspectives represented in our study. It is important to note that because LLM capabilities, interfaces, and institutional policies continue to evolve rapidly these findings reflect students’ experiences during an early period of widespread LLM adoption and may shift as technology and norms mature. These limitations suggest that longitudinal observation and real-time assessment of clinical reasoning processes would strengthen future work.

# Methods

## Ethical Approval and Informed Consent

This study was performed in accordance with the Declaration of Helsinki and underwent review and approval by the Carnegie Mellon Institutional Review Board (STUDY2026_00000032). All participants provided written informed consent prior to participation. Participants were informed that their interviews would be audio-recorded, transcribed, de-identified, and used for research purposes. They were notified of their right to decline participation or withdraw at any time without penalty.

## Setting, Study Design, and Participants

We conducted retrospective semi-structured interviews with U.S. medical students who had completed at least one clinical clerkship. Participants were recruited through snowball sampling methods via non-institutional affiliated channels (GroupMe), allowing us to reach students across multiple institutions. Between January and March 2026, we interviewed 20 medical students (11 MS3, 9 MS4) from six diverse U.S. medical institutions. Seventeen participants reported using AI-based tools (OpenEvidence, ChatGPT, Perplexity, Microsoft CoPilot/Bing AI) during clinical training; two participants reported no LLM use but participated to provide perspectives on avoidance strategies, one participant declined to answer the pre-interview survey. Eligibility criteria included completion of at least one clinical clerkship at a U.S. based medical school and willingness to reflect on LLM use (or non-use) during clinical training. Upon completion participants were offered a $20 Amazon gift card as compensation for their time. To protect participant privacy, references to specific institutions, LLMs, clinical departments, and identifiable clinical details were removed or generalized during transcription. Participant characteristics are presented in Table 1.

## Research Team and Positionality

The research team included physicians with clinical training experience, clinical reasoning expertise, and human-computer interaction (HCI) researchers. This interdisciplinary composition shaped our analysis, grounding findings in both clinical reasoning development and design implications for AI systems. Team members engaged in regular reflexive discussions throughout data collection and analysis to identify and account for disciplinary biases and assumptions that might shape interpretation. These discussions occurred at weekly team meetings where emerging patterns and analytical decisions were reviewed collaboratively.

## Saturation and Thematic Coverage

We assessed the adequacy of our sample using the concept of information power [34]. This means that the sample size needed for a qualitative study depends on the specific of the study aim, the richness of participants’ accounts, and the strength of the analytic strategy. Our narrow, well-specified study aim combined with a multi-institutional sample and structured hybrid deductive-inductive analytic approach supports adequate information power at a sample of 20 participants to serve as an empirical hypothesis-deriving body of work.

We additionally monitored saturation throughout data collection, distinguishing between code saturation (the point at which no new codes emerged) and meaning saturation (the point at which new instances within existing codes stopped adding variation or nuance to our understanding) consistent with established approaches [35].

Code saturation was reached by interview 10, after which the codebook remained stable through the remaining interviews. All 20 transcripts were coded using this finalized set.

Meaning saturation was also monitored from interview 11 onward, tracking whether new annotations within existing codes introduced variation or conditions relevant to our analysis. By interview 18, annotations within existing codes were consistently reiterating patterns already identified rather than introducing new nuance; interview 19-20 confirmed this, indicating saturation had been reached.

## Data Collection

Our semi-structured interview guide was iteratively developed by the research team in collaboration with clinician-researchers with expertise in clinical reasoning and medical education. The guide was piloted with initial participants and refined based on feedback.

Interviews focused on participants' experiences using (or not using) LLMs during clinical clerkships. Participants were asked to recall a specific recent episode of clinical uncertainty and describe: (1) their initial approach to the problem, (2) whether they consulted an LLM, (3) if so, how the LLM-generated information influenced their reasoning, and (4) the outcome of their clinical reasoning processes. Participants also reflected more broadly on factors influencing their LLM use patterns, perceived effects on clinical reasoning, and any concerns regarding long-term reasoning development. The full interview guide with follow-up probes can be found in Supplementary Text 1.

Interviews lasted a median of 31 minutes (range 25-47 minutes). All interviews were audio-recorded and transcribed verbatim. Transcripts were de-identified prior to analysis by removing or generalizing identifying information.

## Clinical Sensemaking as an Analytic Framework

We used clinical sensemaking as a sensitizing and deductive framework for analysis. Clinical sensemaking conceptualizes clinical reasoning as three interconnected activities: (1) framing constructing a meaningful understanding of the clinical problem, (2) inquiry, gathering relevant information about the encounter, and (3) action, deciding on clinical management under conditions of uncertainty. This framework provided an initial structure for examining how and when LLMs became incorporated into participants' reasoning processes across each phase.

## Data Management and Analysis

All audio recordings and transcripts were stored on IRB-approved secure channels with restricted access. Initial coding was conducted using Google Docs comment functions on IRB-approved devices and accounts. Coded excerpts were then exported to Figma for affinity mapping and pattern organization. This study is in accordance with the Consolidated Criteria for Reporting Qualitative Research (COREQ: Supplementary Table 2)

We conducted a hybrid deductive-inductive qualitative analysis integrating coding and affinity mapping throughout.

Deductive phase*:* A group of three coders (EM,AM,TC) first analyzed the transcripts collaboratively. Two members independently coded all 20 transcripts using Google Docs comments according to the clinical sensemaking framework. An initial codebook was developed to deductively characterize participants’ clinical reasoning using the phases of clinical sensemaking (Fig. 1a: framing, inquiry, and action) as high level codes, applied to any segment in which a participant described that phase of their reasoning process. At interview 10 we added codes within each phase, segments were coded as either occurring independently of LLM use or as AI for framing, AI for inquiry, or AI for action when a participant described using an LLMs output in their reasoning during that phase. All transcripts were subsequently re-coded to apply them consistently. After re-coding, coders met to compare results and identify disagreements. Disagreements were resolved through discussion, with a third senior researcher serving as adjudicator when consensus could not be reached.

Inductive phase**:** In parallel, the same three coders (EM,AM,TC) conducted the inductive analysis. Two members independently conducted open coding on transcripts to capture participants' stated rationale, beliefs, and perception regarding their LLM use, independent of the clinical sensemaking phase in which use occurred. An initial round of these free form, descriptive annotations was conducted on the first 10 interviews. These annotations were then compared across transcripts and recurring patterns were consolidated into named inductive codes (AI & Certainty Shifts, Norms and Acceptability of AI Use); annotations whose meaning did not recur across participants remained as freeform descriptive codes and were not consolidated into a named code. All 20 transcripts were then re-coded to apply them consistently. After re-coding, coders met to compare results and identify disagreements. Disagreements were resolved through discussion, with a third senior researcher serving as adjudicator when consensus could not be reached. Supplementary Table 3 provides worked deductive and inductive examples illustrating how transcript excerpts were assigned high-level codes and accompanied by descriptive annotations. Affinity mapping and cross-case comparison: Following coding, we conducted affinity mapping in Figma across three sequential passes (1) defining the usage typology (2) identifying perceived mechanisms of influence, and (3) identifying conditions associated with these mechanisms.

Defining the usage typology: At interview 10 we employed the framework method to define the usage typology [36]. A framework matrix was created in Figma with participants representing a row and deductive code groups (AI for Framing, AI for Inquiry, and AI for Action) represented columns. Annotations were charted into the matrix, and each participant received a summary describing how they used LLMs across the clinical reasoning process. We then aggregated each participants’ inductive codes to summarize why they used LLMs the way they did and how they perceived its effect on their reasoning. These two summaries were combined into a single participant-level profile capturing both usage pattern and rationale. Affinity mapping of these two summaries revealed that participants' predominant phase of LLM use was closely associated with their stated beliefs about its impact on their reasoning (e.g., participants who predominantly incorporated LLM-generated interpretations during framing consistently described a positive perceived impact on their reasoning, even when their codes also reflected occasional use during inquiry or action which defined Scaffolders). The research team then grouped and regrouped these participant-level profiles iteratively across each subsequent interview, with regular discussion to refine groupings. The final three interviews showed the typology was stable across participants (P18-Scaffolder, P19-Delayer, and P20-Avoider). This combined analysis of usage pattern and rationale, aggregated across all 20 participant level profiles, formed the basis of the scaffolder, delayer, and avoider typology)

Identifying perceived mechanisms of influence: We then conducted a second, cross-participant affinity mapping pass, clustering codes across the full sample independent of individual usage type. Examining deductive codes describing LLM use during framing revealed recurring instances in which participants adopted an LLM-generated differential without coming up with their own, and this read alongside inductive codes reflected participants' awareness of this influence, these instances collapsed into a single high-level theme: “Under complexity or time pressure, some participants allowed LLM-generated interpretations to become the starting point for their reasoning without first developing an independent framing, even while recognizing its potential negative effects. ” This theme defined framing substitution. Separately, related inductive codes describing shifts in participants’ confidence following LLM use collapsed into a second high-level theme: “LLM-generated information could increase participants' confidence in presenting a case despite incomplete underlying understanding, which sometimes became apparent when they were required to explain the information in real time.” This theme defined proxy confidence. Supplementary Table 1 provides illustrative examples of how annotations were grouped through cross-participant affinity mapping and synthesized into themes and the resulting mechanisms.

Identifying conditions associated with perceived mechanisms of influence: After defining both mechanisms, we conducted a third affinity mapping pass, returning to the inductive codes to identify recurring conditions under which framing substitution and proxy confidence occurred. Two conditions, evaluation pressure and clinical complexity, recurred across several inductive codes and were grouped together based on this shared pattern. Supplementary Table 1 shows a representative (non-exhaustive) excerpt of this process.

# Data availability

The datasets generated and analyzed during the current study are not publicly available due to the detailed narrative accounts in the interview transcripts that could compromise participant confidentiality through deductive disclosure or re-identification but de-identified transcript annotations are available from the corresponding author on reasonable request.

# Acknowledgements

Not applicable.

# Funding

This study was funded by the Carnegie Mellon University Graduate Student Assembly and Office of the Provost through a Scholarly Project Funding grant awarded to E.M. The funder played no role in study design, data collection, analysis and interpretation of data, or the writing of this manuscript.

# Competing interests

K.M. conducted this work while at Carnegie Mellon University and is currently employed by Microsoft. The remaining authors declare no competing financial or non-financial interests. No commercial LLM vendors had any role in study design, data collection, analysis, manuscript drafting, or editorial control.

# Author Contribution Statement

E.M. conceived and led the study, designed the research methodology, developed the interview guide, conducted participant recruitment and interviews, performed qualitative data analysis, led the development of the conceptual framework, and drafted the manuscript. A.M. and T.C. independently coded the interview transcripts, contributed to thematic analysis and affinity diagramming, and assisted in the interpretation of the findings. E.W., V.S., and K.M. contributed to the conceptual framing of the work, interpretation of the findings, and iterative refinement of the manuscript from Human-Computer Interaction and medical perspectives. J.K., C.M., and D.D. contributed to the conceptual framing of the study, interpretation of the findings, and refinement of results in the context of clinical reasoning. A.P. jointly conceived the study, supervised all stages of the research, contributed to the conceptual framing and interpretation of the findings, secured funding for the project, and provided critical revisions to the manuscript. All authors reviewed, edited, and approved the final manuscript. E.M. takes responsibility for the manuscript.

# References

1. Herpin, L. P. et al. A Student-Centered Approach Towards Implementing Large Language Models (LLMs) in Medical Education. *Med. Sci. Educ.* **36**, 1385–1395 (2026).
2. Ganjavi, C. *et al.* ChatGPT and large language models (LLMs) awareness and use. A prospective cross-sectional survey of U.S. medical students. *PLOS Digit Health* **3**, e0000596 (2024).
3. Kulkarni, S. A., Dhaliwal, G., Teherani, A. & Connor, D. M. Clerkship Students’ Use of Clinical Reasoning Concepts After a Pre-clinical Reasoning Course. *J Gen Intern Med* **40**, 1359–1366 (2025).
4. Papanagnou, D., Ankam, N., Ebbott, D. & Ziring, D. Towards a medical school curriculum for uncertainty in clinical practice. *Med Educ Online* **26**, 1972762 (2021).
5. Ke, Y. et al. AI-induced never-skilling in medical education. *Nat Med* **32**, 1997–2006 (2026).
6. Jay, R. *et al.* Clinical reasoning—the essentials for teaching medical students, trainees and non-medical healthcare professionals. *Br. J. Hosp. Med. (Lond)* **85**, 1–8 (2024).
7. Elhilali, A., Ngo, A. S.-H., Reichenpfader, D. & Denecke, K. Large Language Model–Based Patient Simulation to Foster Communication Skills in Health Care Professionals: User-Centered Development and Usability Study. *JMIR Med Educ* **11**, e81271 (2025).
8. Bicknell, B. T. *et al.* ChatGPT-4 Omni Performance in USMLE Disciplines and Clinical Skills: Comparative Analysis. *JMIR Med Educ* **10**, e63430 (2024).
9. Lucas, H. C., Upperman, J. S. & Robinson, J. R. A systematic review of large language models and their implications in medical education. *Med Educ* **58**, 1276–1285 (2024).
10. Brügge, E. *et al.* Large language models improve clinical decision making of medical students through patient simulation and structured feedback: a randomized controlled trial. *BMC Med Educ* **24**, 1391 (2024).
11. Elkin, P. L. *et al.* Semantic Clinical Artificial Intelligence vs Native Large Language Model Performance on the USMLE. *JAMA Netw Open* **8**, e256359 (2025).
12. Roemer, A. *et al.* Large language models enhance diagnostic reasoning of medical students in rheumatology: a randomized controlled trial. *BMC Med Educ* **26**, 579 (2026).
13. Kämmer, J. E. *et al.* Effects of interacting with a large language model compared with a human coach on the clinical diagnostic process and outcomes among fourth-year medical students: study protocol for a prospective, randomised experiment using patient vignettes. *BMJ Open* **14**, e087469 (2024).
14. Aster, A. *et al.* ChatGPT and Other Large Language Models in Medical Education — Scoping Literature Review. *Med. Sci. Educ.* **35**, 555–567 (2024).
15. Brodeur, P. G. *et al.* Performance of a large language model on the reasoning tasks of a physician. *Science* **392**, 524–527 (2026).
16. Kücking, F. *et al.* Automation Bias in AI-Decision Support: Results from an Empirical Study. *Stud Health Technol Inform* **317**, 298–304 (2024).
17. Nguyen, T. ChatGPT in Medical Education: A Precursor for Automation Bias? *JMIR Med Educ* **10**, e50174 (2024).
18. Abdelwanis, M., Alarafati, H. K., Tammam, M. M. S. & Simsekler, M. C. E. Exploring the risks of automation bias in healthcare artificial intelligence applications: A Bowtie analysis. *J. Saf. Sci. Resil.* **5**, 460–469 (2024).

19. Koufidis, C., Manninen, K., Nieminen, J., Wohlin, M. & Silén, C. Clinical sensemaking: Advancing a conceptual learning model of clinical reasoning. *Med Educ* **58**, 1515–1527 (2024).
20. Custers, E. J. F. M. Thirty years of illness scripts: Theoretical origins and practical applications. *Med. Teach.* **37**, 457–462 (2015).
21. Passi, S. & Vorvoreanu, M. Overreliance on AI: Literature Review. Microsoft Technical Report MSR-TR-2022-12 (Microsoft Research, 2022).
22. Buçinca, Z., Malaya, M. B. & Gajos, K. Z. To Trust or to Think: Cognitive Forcing Functions Can Reduce Overreliance on AI in AI-assisted Decision-making. *Proc. ACM Hum.-Comput. Interact.* **5**, 188:1-188:21 (2021).
23. Epley, N. & Gilovich, T. The Anchoring-and-Adjustment Heuristic: Why the Adjustments Are Insufficient. *Psychol Sci* **17**, 311–318 (2006).
24. Goddard, K., Roudsari, A. & Wyatt, J. C. Automation bias: a systematic review of frequency, effect mediators, and mitigators. *J Am Med Inform Assoc* **19**, 121–127 (2012).
25. Reis, M. *et al.* Reduced symptom reporting quality during human–chatbot versus human–physician interactions. *Nat. Health* 1–4 (2026) doi:10.1038/s44360-026-00116-y.
26. Gupta, S., Howden, S., Moffat, M., Pope, L. & Kennedy, C. Negotiating the dual role of performer and learner: Medical students’ impression management in the clinical learning environment. *Medical Teacher* **47**, 1804–1814 (2025).
27. McGaghie, W. C. Evaluation Apprehension and Impression Management in Clinical Medical Education. *Acad Med* **93**, 685–686 (2018).
28. Van Der Vleuten, C. P. M. & Schuwirth, L. W. T. Assessing professional competence: from methods to programmes. *Med Educ* **39**, 309–317 (2005).
29. Heeneman, S., Oudkerk Pool, A., Schuwirth, L. W. T., van der Vleuten, C. P. M. & Driessen, E. W. The impact of programmatic assessment on student learning: theory versus practice. *Med Educ* **49**, 487–498 (2015).
30. Sivaraman, V. *et al.* Intelligent Reasoning Cues: A Framework and Case Study of the Roles of AI Information in Complex Decisions. in *Proceedings of the 2026 CHI Conference on Human Factors in Computing Systems* 1–21 (Association for Computing Machinery, New York, NY, USA, 2026). doi:10.1145/3772318.3790953.
31. Vasconcelos, H. *et al.* Explanations Can Reduce Overreliance on AI Systems During Decision-Making. *Proc. ACM Hum.-Comput. Interact.* **7**, 129:1-129:38 (2023).
32. Yang, Q., Steinfeld, A. & Zimmerman, J. Unremarkable AI: Fitting Intelligent Decision Support into Critical, Clinical Decision-Making Processes. in *Proceedings of the 2019 CHI Conference on Human Factors in Computing Systems* 1–11 (Association for Computing Machinery, New York, NY, USA, 2019). doi:10.1145/3290605.3300468.
33. Amershi, S. *et al.* Guidelines for Human-AI Interaction. in *Proceedings of the 2019 CHI Conference on Human Factors in Computing Systems* 1–13 (Association for Computing Machinery, New York, NY, USA, 2019). doi:10.1145/3290605.3300233.
34. Malterud, K., Siersma, V. D. & Guassora, A. D. Sample Size in Qualitative Interview Studies: Guided by Information Power. *Qual Health Res* **26**, 1753–1760 (2016).
35. Hennink, M. M., Kaiser, B. N. & Marconi, V. C. Code Saturation Versus Meaning Saturation: How Many Interviews Are Enough? *Qual Health Res* **27**, 591–608 (2017).

36. Gale, N. K., Heath, G., Cameron, E., Rashid, S. & Redwood, S. Using the framework method for the analysis of qualitative data in multi-disciplinary health research. *BMC Med Res Methodol* **13**, 117 (2013).

# Supplementary Materials

**Supplementary Table 1.** Analytic progression from high-level codes to cross-participant mechanisms via affinity mapping

| Source High Level Codes | Results Mechanism | Cross-Participant Theme | Contributing Affinity Mapping Cluster | Transcript Annotations |
| --- | --- | --- | --- | --- |
| AI for Framing | Framing Substitution | Under complexity or time pressure, some participants allowed LLM-generated interpretations to become the starting point for their reasoning without first developing an independent framing, even while recognizing its potential negative effects. | AI reported to influence reasoning development when used during early starting points. | • Participant used AI on undifferentiated patient to get a starting point in reasoning<br>• Uses LLM to get a starting point for a complex patient where they had no leads<br>• States using AI has decreased their critical thinking skills and it’s addictive<br>• States AI directs their reasoning when they don’t have a starting point |
| | | | AI reported to reduce the amount of cognitive load, which can be ideal in environments with evaluation pressure. | • States they used the LLM due to time pressure to give answer about a question to attending<br>• Reports AI decreases the amount of mental energy to read articles<br>• States they ask the LLM to not be embarrassed since they feel the need to perform in front of the attendings<br>• States they turn to the LLM in a time crunch<br>• States the pressure of being evaluated can make trainees use it because they know it will be right |
| AI and Certainty Shifts, Norms & Acceptability of AI Use | Proxy Confidence | LLM-generated information could increase participants' confidence in presenting a case despite incomplete underlying understanding, which sometimes became apparent when they were required to explain the information in real time. | Participants report increased confidence when using AI tools for presentations and clinical reasoning | • Participant reports AI increases confidence on presentation, received praise from attendings<br>• States using the tool can boost your performance because you stand out by |
| | | | | referencing certain guidelines and knowledge<br>• States using AI tool before giving presentations helped make them feel more comfortable, they wanted to make sure they didn’t miss anything<br>• States using the tool can increase their confidence when presenting or acting on a case |
| | | | Using AI can create a state of perceived readiness and confidence when presenting to attendings, but sometimes participants don’t fully understand the content they are presenting. | • Reports attending poking holes in the reasoning they presented from the LLM<br>• States they are anxious when presenting less familiar LLM outputs to attendings<br>• Notes they can't reason through the diagnosis sometimes, and when they present to experienced clinicians they disagree with them<br>• States AI exposes you to a level of information you may not be able to process but recommends you put it in the plan anyways |

**Caption:** Representative (non-exhaustive) examples illustrating how high-level codes were aggregated through affinity mapping into cross-participant themes, and ultimately synthesized into framing substitution and proxy confidence. A subset of supporting transcript annotation is shown for each cluster; the full set of contributing annotations is not reproduced here.

**Supplementary Table 2.** Completed COREQ checklist for this qualitative study.

| Topic | Item | Guide Questions/ Description | Description |
| --- | --- | --- | --- |
| **Domain 1: Research team and reflexivity** | | | |
| *Personal characteristics* | | | |
| Interviewer/facilitator | 1 | Which author/s conducted the interview or focus group? | Interviews were conducted by EM, AM, TC. |
| Credentials | 2 | What were the researcher’s credentials? E.g. PhD, MD | EM, MS<br>AM, BS<br>TC, Undergraduate<br>EW, BS<br>VS, PhD<br>KM, PhD<br>JK, MD, MS<br>CM, MD, MSEd<br>DD, MD, MS<br>AP, PhD |
| Occupation | 3 | What was their occupation at the time of the study? | EM – MD/ PHD Student<br>AM – PhD Student<br>TC – Undergraduate Student<br>EW – MD/ PhD Student<br>VS – Postdoctoral Researcher<br>KM – Applied Research Scientist<br>JK – Professor<br>CM – Assistant Professor<br>DD – Associate Professor<br>AP – Associate Professor |
| Gender | 4 | Was the researcher male or female? | EM, male<br>AM, male<br>TC, female<br>EW, male<br>VS, male<br>KM, female<br>JK, male<br>CM, male<br>DD, female,<br>AP, male |
| Experience and training | 5 | What experience or training did the researcher have? | **EM:** MD/PhD (Human-Computer Interaction) student with formal training in qualitative and mixed-methods research and clinical clerkship experience; led codebook development, analysis, and manuscript writing.<br>**AM:** PhD student in Human-Computer Interaction with a focus on healthcare AI and formal training in qualitative and mixed-methods research; co-coded transcripts and contributed to codebook development.<br>**TC:** Undergraduate student in Human-Computer Interaction with formal training |
| | | | in qualitative methods, trained in the study's coding framework by EM; co-coded transcripts.<br>**EW:** MD/PhD (Computational Biology) student with experience in mixed-methods healthcare AI research; contributed to study design and manuscript review.<br>**VS:** Postdoctoral researcher with a PhD in Human-Computer Interaction and experience in mixed-methods healthcare AI research; contributed to study design and interpretation of findings.<br>**KM:** PhD in Human-Computer Interaction with experience in mixed-methods healthcare AI research; contributed to study design and interpretation of findings.<br>**JK:** Physician with extensive experience in mixed-methods HCI research and clinical decision-making; contributed to study design and interpretation of findings.<br>**CM:** Hospitalist clinician-educator with research and teaching focus on clinical reasoning education and the effects of AI on trainees' medical decision-making; contributed interpretation of findings.<br>**DD:** Physician-educator with research focus on clinical reasoning and medical education curriculum development; contributed to interpretation of findings.<br>**AP:** Research faculty in Human-Computer Interaction with expertise in data visualization, explainable AI, and data-driven medicine; contributed to study design and interpretation of findings. |
| *Relationship with participants* | | | |
| Relationship established | 6 | Was a relationship established prior to study commencement? | A prior professional relationship existed between a member of the research team and a subset of participants (7 of 20) before study commencement, consistent with the study’s recruitment through non-institutional peer networks networks. No prior relationship existed for the remaining participants. |
| Participant knowledge of<br>the interviewer | 7 | What did the participants know about the researcher? e.g. personal goals, reasons for doing the research | Participants were informed of the study’s purpose and the researcher’s role through recruitment materials (distributed via peer networks) and a brief introductory statement at the start of each interview presented as a part of the informed consent process. |
| Interviewer characteristics | 8 | What characteristics were reported about the inter viewer/facilitator? e.g. Bias, assumptions, reasons and interests in the research topic | Interviewers were trained to minimize bias and maintain a neutral, supportive stance during data collection. EM had prior research experience developing frameworks for understanding AI’s influence on clinical reasoning (e.g., Intelligent Reasoning Cues framework). |
| **Domain 2: Study design** | | | |
| *Theoretical framework* | | | |
| Methodological orientation and Theory | 9 | What methodological orientation was stated to underpin the study? e.g. grounded theory, discourse analysis, ethnography, phenomenology, content analysis | The study was guided by the clinical sensemaking framework and used a hybrid deductive-inductive qualitative approach. |
| *Participant selection* | | | |
| Sampling | 10 | How were participants selected? e.g. purposive, convenience, consecutive, snowball | Participants were recruited via snowball sampling through non-institutional peer networks (GroupMe). |
| Method of approach | 11 | How were participants approached? e.g. face-to-face, telephone, mail, email | Participants were approached through digital messages (GroupMe) posted by a professional contact of the research team (who did not participate in the study). |
| Sample size | 12 | How many participants were in the study? | N = 20 |
| Non-participation | 13 | How many people refused to participate or dropped out? Reasons? | No enrolled participants withdrew; because recruitment used open posts to peer networks, the number reached who did not respond is unknown. |
| *Setting* | | | |
| Setting of data collection | 14 | Where was the data collected? e.g. home, clinic, workplace | All interviews were conducted remotely via Zoom videoconferencing in private locations. |
| Presence of non-participants | 15 | Was anyone else present besides the participants and researchers? | No. |
| Description of sample | 16 | What are the important characteristics of the sample? e.g. demographic data, date | All participants identified as U.S. medical students who had completed at least one clinical clerkship, drawn from six institutions between January and March of 2026. Full demographic data is presented in Table 1. |
| *Data collection* | | | |
| Interview guide | 17 | Were questions, prompts, guides provided by the authors? Was it pilot tested? | A semi-structured guide was used , informed by the clinical sensemaking framework with open-ended questions and probes. The guide was iteratively |
| | | | developed and piloted with 3 medical students in mock interviews before full data collection. |
| Repeat interviews | 18 | Were repeat inter views carried out? If yes, how many? | No repeat interviews were conducted. |
| Audio/visual recording | 19 | Did the research use audio or visual recording to collect the data? | Interviews were audio-recorded with participant consent. |
| Field notes | 20 | Were field notes made during and/or after the interview or focus group? | No field notes were taken. |
| Duration | 21 | What was the duration of the inter views or focus group? | Interviews lasted a median of 31 minutes (range 25-47) |
| Data saturation | 22 | Was data saturation discussed? | Yes both code and meaning saturation were assessed and used to guide the final sample size following an information power framework. |
| Transcripts returned | 23 | Were transcripts returned to participants for comment and/or correction? | No. |
| **Domain 3: analysis and findings** | | | |
| *Data analysis* | | | |
| Number of data coders | 24 | How many data coders coded the data? | Two of the three researchers (EM, AM, and TC) independently coded the data. Discrepancies were resolved through discussion, with AP or CM serving as adjudicator. Any remaining uncertainties were discussed with AP, CM, DD, and JK. |
| Description of the coding tree | 25 | Did authors provide a description of the coding tree? | Yes. |
| Derivation of themes | 26 | Were themes identified in advance or derived from the data? | Themes were derived both deductively (From the clinical sensemaking framework) and inductively from the data. |
| Software | 27 | What software, if applicable, was used to manage the data? | Google Docs was used for storage of coded transcripts, Zoom for storage of audio. Figma was used for affinity mapping. All accounts and applications were CMU IRB approved. |
| Participant checking | 28 | Did participants provide feedback on the findings? | No. |
| *Reporting* | | | |
| Quotations presented | 29 | Were participant quotations presented to illustrate the themes/findings? Was each quotation identified? e.g. participant number | Yes. |
| Data and findings consistent | 30 | Was there consistency between the data presented and the findings? | Yes, findings are consistently supported by participant quotes, with triangulation between deductive and inductive codes strengthening credibility of the typology and perceived mechanisms of influence. |
| Clarity of major themes | 31 | Were major themes clearly presented in the findings? | Major themes (the usage typology, framing substitution, and proxy confidence) are clearly outlined and structured in the results. |
| Clarity of minor themes | 32 | Is there a description of diverse cases or discussion of minor themes? | Minor and nuanced cases are described, including participants who reported that their predominant usage type was shifted over time in response to specific experiences (P04, P13), discussed as evidence that these usage types may likely evolve rather than remain fixed. |

**Supplementary Table 3.** Illustrative Examples of deductive and inductive coding across analytic level

| Analytical Level | Deductive Example | Inductive Example |
|---|---|---|
| High Level Code | AI for framing | AI and Certainty Shifts |
| Transcript Excerpt | *If you have a new patient presenting and they haven’t been completely worked up yet, then, using [the LLM] to start forming a plan or a differential is also helpful.* - P18 (S) | *LLMs increase my confidence in my presentation. Attendings have even complimented me on how cohesive it was versus other students.* - P19 (D) |
| Transcript Annotation | Participant used AI on an undifferentiated patient to get a starting point in reasoning | Participant reports AI increases confidence on presentation, received praise from attendings |

**Caption:** Representative excerpts demonstrate the progression from raw transcript data to analytic codes for both deductive and inductive coding approaches.

# **Supplementary Text 1.** Interview Guide

Preface for Participants

Hi, thank you so much for taking the time to meet with me today. My name is ___________, and I’ll be leading this session.

This study is about understanding how medical trainees make sense of clinical situations during clinical training, particularly moments of uncertainty: when things aren’t immediately clear and you’re figuring out how to move forward. We’re interested in your thinking process: how you framed the situation, what information you sought out, and how different resources may have shaped your understanding.

Just to be clear, this is not an evaluation of your clinical performance, your medical knowledge, or whether using any particular tools is “right” or “wrong.” There are no correct answers here. We’re interested in *how you think*, not what the “best” decision would have been in hindsight.

Some people choose to talk about using tools like textbooks, online resources, or AI-based systems; others don’t. That’s completely fine either way. You don’t need to justify your choices, and you can skip any question you don’t feel comfortable answering.

I will be audio-recording the session so I can accurately capture your words. Your responses will be kept confidential, and any identifying details will be removed during transcription and analysis. Participation is completely voluntary, and you can pause or stop the interview at any time.

I will start audio recording this session now.

## A. Episode Identification

(Goal: get a real clinical episode)

1. Think back to today (or your most recent clinical day). Can you describe a moment where you felt genuinely unsure about a patient?
2. What was confusing or ambiguous about the situation at first?

## B. Framing the Situation

3. At that moment, how were you thinking about what the main problem was?
4. Did that understanding feel stable, or were you still searching for a way to frame the case?
5. What did you feel you needed in order to move forward?

## C. Inquiry & Information Seeking

6. What did you do next to make sense of the situation?
7. What resources or tools did you turn to, if any? *(Don’t lead with AI)*
8. (If AI is mentioned)
What prompted you to use that tool at that moment?
9. What were you hoping it would help you with?
(Probe: organize, narrow, confirm, explain, reassure)

## D. AI’s Role in Decision Making (Core Section)

10. How did the AI response change how you were thinking about the case?
11. Did it introduce new possibilities, or did it help narrow things down?
12. Did it change the questions you were asking or stop asking?

13. Did you verify or cross-check what it gave you? Why or why not?

**E. Action & Readiness**

14. How did this influence what you planned to say or do next?
15. Did it affect how confident you felt presenting or acting on the case?
16. If you hadn’t used the AI tool, what do you think you would’ve done differently?

**F. Tensions, Trust, and Authority**

17. How did you feel about using the AI tool in that moment?
18. Did using it feel helpful, uncomfortable, risky, or something else?
19. How did you decide how much to trust what it gave you?
20. If what the AI suggested conflicted with a resident or attending, how would you handle that?

**G. Reflection & Meaning**

21. What role do you feel AI played in your thinking in that situation?
22. Is there anything educators misunderstand about how students use AI during rotations?
23. Anything else about this experience that feels important?